\documentclass[twocolumn,aps,prl,superscriptaddress,longbibliography]{revtex4-2}

\usepackage{graphicx,color,xcolor}
\usepackage[
    colorlinks=true,
    urlcolor=blue,
    linkcolor=blue,
    citecolor=blue,
    breaklinks
]{hyperref}

\usepackage{amsmath}
\usepackage{amsfonts}
\usepackage{amssymb}
\usepackage{braket}

\usepackage{etoolbox}

\begin{document}

\title{
Quantum Geometry of Scrambling Clifford Circuits   
}

\author{Tobias Micklitz}
    \affiliation{Centro Brasileiro de Pesquisas F\'isicas, Rua Xavier Sigaud 150, 22290-180, Rio de Janeiro, Brazil} 

\date{\today}

\begin{abstract}
How much of the quantum geometry of generic chaos is already contained in Clifford dynamics? 
We show that much of it survives, 
even though Clifford quantum geometry is organized 
by primitive Pauli orbits rather than random spectral gaps. 
For Haar-random Clifford dynamics, the primitive orbit generated by any fixed 
nontrivial Pauli string typically has a length that scales with the 
Hilbert-space dimension, implying the 
same leading susceptibility scaling as in random-matrix chaos. 
Moreover, for random perturbations supported on a single unsigned Pauli orbit, 
the fidelity-susceptibility distribution nearly reproduces the 
GUE result after a single scale adjustment. 
Differences from random-matrix geometry become apparent 
in exponentially rather than algebraically suppressed rare responses, and 
for perturbations supported on signed or across multiple Pauli orbits. 
Numerical results for random scrambling Clifford circuits support 
the same leading orbit-length and susceptibility scaling beyond the Haar ensemble.
Our results identify Pauli orbits as a distinct route 
to RMT-like quantum-geometric response.
\end{abstract}

\maketitle

{\it Introduction:---}Clifford circuits occupy a distinguished position in quantum 
many-body dynamics and quantum information. They underlie the stabilizer formalism, 
quantum error correction, randomized benchmarking, and the separation between 
efficiently simulable stabilizer dynamics and genuinely non-Clifford, or magic, 
resources~\cite{Gottesman1997,AaronsonGottesman2004,MagesanGambettaEmerson2011,BravyiKitaev2005,BravyiGosset2016}. 
At the same time, random Clifford circuits reproduce low-order Haar moments~\cite{Webb2016,Zhu2017}  
and can efficiently scramble Pauli operators~\cite{NahumVijayHaah2018,FarshiEtAl2022}, 
thereby mimicking aspects of generic quantum chaos.  
Related recent work has compared a variety of chaos probes across
Clifford-related and Haar-random dynamics~\cite{CusumanoEspositoHamma2026}. 
A much less explored question is how far strongly scrambling, yet classically tractable, 
quantum dynamics can reproduce the parametric response characteristic of quantum-chaotic 
systems. 

Quantum geometry provides a sensitive probe of this question~\cite{
ProvostVallee1980,Berry1984,ZanardiPaunkovic2006,
KolodrubetzSelsMehtaPolkovnikov2017,Pandey2020}. 
For a parameter-dependent unitary $U(\boldsymbol{\lambda})$, 
the quantum geometric tensor (QGT) 
characterizes the infinitesimal sensitivity of its eigenstates to perturbations of the dynamics. 
Here we focus on its diagonal components, which define the fidelity susceptibility (FS). 
In generic chaotic systems, 
the FS is closely tied to 
random-matrix level statistics~\cite{SierantZakrzewski2019,
PennerOppenZarandZirnbauer2021}. 
The response of an eigenstate $n$ to a unitary perturbation generated by $V$ is controlled by the 
random quasienergy gaps $\Delta_{nm}$ as 
$g_n[V]\sim \sum_{m\neq n}|V_{nm}|^2\sin^{-2}(\Delta_{nm}/2)$. 
 For normalized perturbations, typical squared matrix elements  
and ordered quasienergy gaps both scale 
as $|V_{nm}|^2\sim 1/D$, $\Delta_{nm}\sim |n-m|/D$, with $D$ the Hilbert space dimension,
yielding the characteristic chaotic scaling $g_n\sim D$.

By contrast, Clifford dynamics is organized in a fundamentally different way. 
In the Heisenberg picture, a Clifford unitary maps Pauli strings 
to Pauli strings~\cite{Gottesman1997,AaronsonGottesman2004},
 so that its adjoint action is a signed permutation 
 of the Pauli basis. 
Nontrivial Pauli operators therefore decompose into primitive Pauli
orbits, a structure previously exploited in studies of Clifford operator
dynamics and spectral statistics~\cite{SuchslandMoessnerClaeys2025,
Szombathy2025}. 
In the QGT, the same Clifford unitary thus plays two roles. Its eigenstates 
define the geometric tensor, while the perturbations 
probing the geometry are naturally  organized by 
its adjoint action. 
Specifically, we show that the Pauli-orbit harmonics 
diagonalize the state-averaged QGT, 
defining independent response channels with eigenvalues
\begin{align}
\lambda_{\ell,k}
=
\frac{1}{
4\sin^2\left(\pi(k+\nu_\ell/2)/l_\ell\right)},
\label{eq:intro_spectrum}
\end{align}
where $l_\ell$ the primitive orbit length, $\nu_\ell=0,1$
distinguishes unsigned and signed orbits, and $k=1-\nu_\ell,\ldots ,l_\ell-1$. 
For $k\ll l_\ell$, 
the channel strengths obey the inverse-square scaling
$\lambda_{\ell,k}
\sim
l_\ell^2/\left(k+\nu_\ell/2\right)^2$
with low-frequency modes of order $l_\ell^2$,
reminiscent of the $1/\Delta^2_{nm}$ 
scaling in random-matrix theory.
Here, however,   
the inverse-square structure arises from the deterministic 
harmonics of Pauli orbits.

This raises a basic question: to what extent can such a rigid,
deterministic orbit structure in  
Clifford circuits 
nevertheless reproduce the quantum 
geometry of random-matrix chaos? 
Here we answer this question for strongly scrambling Clifford circuits. 
We give an orbit-resolved description of their quantum geometry 
and proceed from simple to increasingly general perturbations: 
first the state-averaged response to a single Pauli string, 
then the susceptibility statistics of random perturbations 
supported on one primitive orbit, and finally random perturbations 
spanning multiple Pauli orbits.
The resulting picture reveals both
a close correspondence with random-matrix behavior and
sharp signatures of the underlying Clifford orbit structure.

{\it Quantum geometry of Clifford circuits:---}For a parameterized family of unitaries
$U(\boldsymbol{\lambda})=e^{i\sum_V \lambda_V V}U_0$, with eigenstates
$|\alpha(\boldsymbol{\lambda})\rangle$, matrix elements of the QGT associated with 
perturbation directions $V$, $W$ read 
\begin{align}
g_{VW}^{(\alpha)}
&=
\langle \partial_V \alpha | \partial_W \alpha \rangle
-
\langle \partial_V \alpha | \alpha \rangle
\langle \alpha | \partial_W \alpha \rangle,
\label{eq:QGT_def}
\end{align}
where
$|\partial_V\alpha\rangle
\equiv
\partial_{\lambda_V}
|\alpha(\boldsymbol{\lambda})\rangle|_{\boldsymbol{\lambda}=0}$
the eigenstate response in direction $V$. 
Applying standard perturbation theory~\cite{CohenTannoudji2019} 
to a Clifford circuit,  
defined by the unitary $U_0$ with eigenphases
$U_0|\alpha\rangle=e^{i\phi_\alpha}|\alpha\rangle$, 
then gives the spectral representation
of the state-averaged diagonal elements of the QGT,
\begin{align}
g[V]
&=
\frac{1}{4D}
\sum_\alpha
\sum_{\beta\neq\alpha}
\frac{
|\langle \alpha|V|\beta\rangle|^2 
}{
\sin^2(\Delta_{\alpha\beta}/2)
},
\label{eq:state_susceptibility}
\end{align}
where 
$g[V]=D^{-1}\sum_\alpha g_{VV}^{(\alpha)}$, 
$D$ is the Hilbert-space dimension and
$\Delta_{\alpha\beta}=\phi_\alpha-\phi_\beta$, defined modulo $2\pi$.
Perturbations commuting with $U_0$ 
probe gauge directions rather than transverse metric deformations, and 
are excluded in Eq.~\eqref{eq:state_susceptibility}.

For an adjoint eigenoperator of Heisenberg evolution
$U_0^\dagger V_\omega U_0 
=
e^{i\omega}V_\omega$,  and $V_\omega|\alpha\rangle$ is 
an eigenstate of $U_0$ with eigenphase $e^{i(\phi_\alpha-\omega)}$. 
Nonzero adjoint-frequency perturbations therefore connect distinct phase sectors, 
and Eq.~\eqref{eq:state_susceptibility} reduces to
\begin{align}
g[V_\omega]
&= 
\frac{1}{4D\sin^2(\omega/2)}
\mathrm{tr}\left(V_\omega^\dagger V_\omega\right).
\label{eq:projector_QGT}
\end{align} 
This motivates organizing quantum geometry in terms of operator-orbits. 
Starting from a Pauli string $P_a$, define 
\begin{align}
    \label{eq:Pauli_orbit}
P_a(t)
&=
(U_0^\dagger)^t P_a U_0^t.
\end{align}
Since the Pauli group is finite,   
every Pauli label belongs to a primitive orbit
\begin{align}
    \label{eq:orbit}
\mathcal O_\ell
&=
\{ P_a(0),P_a(1),\ldots,P_a(l_\ell-1) \},
\end{align} 
of some length $l_\ell$. 
The corresponding Pauli operator may return to itself or to its negative,
defining unsigned ($\nu_\ell=0$) 
and signed ($\nu_\ell=1$)
orbits through $P_a(l_\ell)=(-1)^{\nu_\ell}P_a(0)$~\cite{SuchslandMoessnerClaeys2025,Szombathy2025}. 
Orbit Fourier modes 
$P_{\ell,k}$ with $k=0,...,l_\ell-1$~\cite{footnote1}, 
 diagonalize the adjoint Clifford action,
\begin{align}
U_0^\dagger P_{\ell,k}U_0
&=
e^{i\omega_{\ell,k}}P_{\ell,k},
\label{eq:adjoint_eigenmode}
\end{align}
with eigenphases  
$\omega_{\ell,k}
=
2\pi\left(k+\nu_\ell/2\right)/l_\ell$.
The non-identity Pauli strings thus decompose into 
 orthogonal
primitive-orbit subspaces, each resolved into adjoint-frequency modes,
providing the natural organization of Clifford quantum geometry.

For an adjoint eigenmode  
$V_\omega=P_{\ell,k}$, with $\omega= \omega_{\ell,k}\neq0$~\cite{footnote2}, 
using orthogonality, 
$\mathrm{tr}(P_{\ell,k}^\dagger P_{\ell',k'})=D\delta_{\ell,\ell'}\delta_{kk'}$, 
 Eq.~\eqref{eq:projector_QGT} gives 
$g[P_{\ell,k}]
=
1/\left(4\sin^2(\pi (k+\nu_\ell/2)/l_\ell)\right)$. 
Thus each primitive orbit of length $l_\ell$   
contributes the tower of QGT channels, 
announced in Eq.~\eqref{eq:intro_spectrum},
with low-frequency modes on long primitive cycles 
 providing the most strongly responsive channels of Clifford quantum geometry.  
 We next discuss how this orbit structure reproduces, and ultimately departs from, 
 random-matrix quantum geometry.

{\it Pauli perturbations:---}While Eq.~\eqref{eq:intro_spectrum} 
reveals strongly responsive orbit channels,
a Pauli string $P_a(t_0)$ belonging to an orbit~\eqref{eq:orbit} 
is localized at one point of the orbit, and  
has equal spectral weight $1/l_\ell$ in each of the 
orbit-harmonics $P_{\ell,k}$.
Consequently, 
\begin{align}
g_+[P_a(t_0)]
&=
\frac{l_\ell^2-1}{12l_\ell}
\simeq
\frac{l_\ell}{12},
\qquad 
g_-[P_a(t_0)] 
=
\frac{l_\ell}{4},
\label{eq:local_Pauli}
\end{align}
for unsigned and signed orbits, respectively, 
where we used that   
$g[P_a (t_0)]=l_\ell^{-1}\sum_k g[P_{\ell, k}]$, 
with the sum running over the orbit-harmonics of
Eq.~\eqref{eq:intro_spectrum}.

\begin{figure}
    \centering
        \includegraphics[width=.8\linewidth]{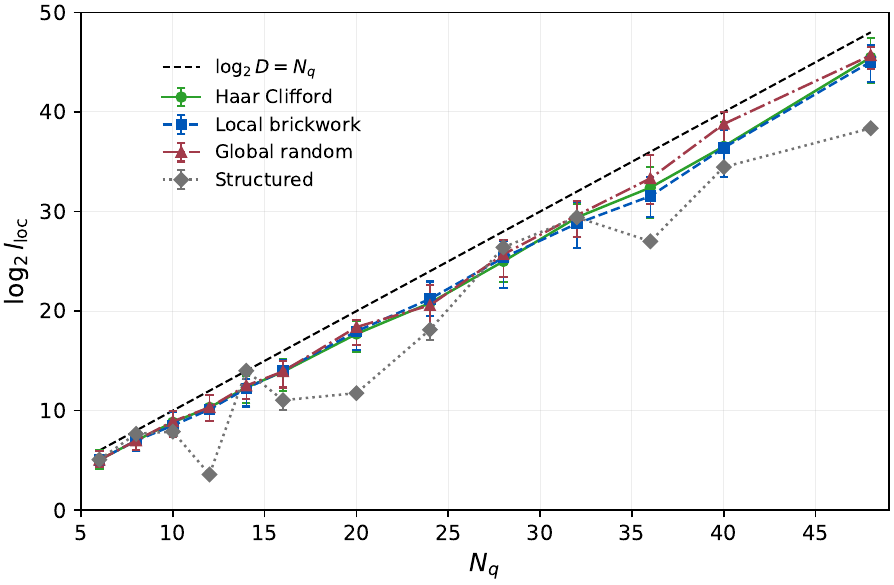} 
        \caption{
Scaling of local Pauli-string orbit lengths for different Clifford-circuit
architectures. Symbols show the median of $\log_2 l_{\rm loc}$ at fixed qubit
number $N_q$, with error bars indicating the interquartile range 
(25th-75th percentile) of the orbit-length distribution. 
The dashed
line marks the Hilbert-space scale $\log_2D=N_q$. Haar-random Clifford
evolution approaches this scale as established analytically below. Random
brickwork and global circuits closely track the same scaling over the accessible
system sizes, while the structured circuit exhibits pronounced
architecture-dependent orbit-length effects.
}
\label{fig1}
    \end{figure}

For a Haar-random Clifford unitary, the primitive orbit generated by any fixed
nonidentity Pauli string has, with probability approaching one, a  
length that scales with the Hilbert-space dimension $D$, up to subexponential 
corrections, consistent with earlier numerical studies of
Clifford orbit-length distributions~\cite{Szombathy2025}. 
More precisely, if $l_\ell(P)$ denotes the primitive orbit length of a fixed 
nonidentity Pauli string $P$, then, for every $\epsilon>0$,
\begin{align}
{\rm Prob}\left(
D^{1-\epsilon}
<
l_\ell(P)
<
D^{1+\epsilon}
\right)
\xrightarrow[N_q\to\infty]{}
1,
\label{eq:haar_clifford_orbit}
\end{align}
with $D=2^{N_q}$, and $N_q$ the qubit number. 

Transitivity of the symplectic Clifford action on nonzero Pauli labels makes
these orbit-length statistics independent of the chosen nonidentity seed.
In particular, for the Haar ensemble this includes the local Pauli strings
$X_i,Y_i,Z_i$ used in Fig.~\ref{fig1}. 
The upper bound in Eq.~\eqref{eq:haar_clifford_orbit} follows directly from
the maximal-element-order bound for binary symplectic groups~\cite{Spiga2013}, while a proof
of the nontrivial lower bound, 
based on the symplectic representation of Clifford dynamics and
the reciprocal-polynomial structure of symplectic characteristic polynomials,
is given in the Supplemental Material. 
As shown in Fig.~\ref{fig1}, random
brickwork and global Clifford circuits are numerically consistent with the
same leading scaling, suggesting that the Haar result extends more broadly
to scrambling Clifford dynamics.

Combining this result with Eq.~\eqref{eq:local_Pauli}, Pauli string 
susceptibilities have the same leading Hilbert-space scaling as in random matrix theory (RMT),
$g \sim l_\ell(P)\sim D$, up to subexponential corrections,
despite their entirely different orbit-based origin. 
The hierarchy of geometric scales likewise matches RMT, where  
nearest-neighbor levels with $\Delta\sim D^{-1}$ generate high-susceptibility channels
$\lambda\sim D^2$, while normalized random-matrix perturbations yield
$g\sim D$. Clifford circuits realize the same hierarchy through
orbit harmonics. Scaling alone therefore does not distinguish strongly
scrambling Clifford dynamics from random-matrix chaos, motivating us to turn
to the statistics of geometric response.

{\it Quantum geometry statistics:---}To go beyond response scaling, 
we first consider random perturbations supported on a fixed primitive 
orbit $\mathcal O_\ell$
(generic perturbations have support on multiple orbit sectors 
and are considered below). 
Expressing them in terms of a real basis of orbit Fourier modes~\cite{footnote3}, 
 Eq.~\eqref{eq:projector_QGT}
 gives 
\begin{align}
g[V_\ell]
&=
\sum_k
\frac{x_{\ell,k}^2+y_{\ell,k}^2}
{4\sin^2(\pi (k+\nu_\ell/2)/l_\ell)}
+
\frac{z_\ell^2}{4} \delta_{l_\ell+\nu_\ell,{\rm even}},
\label{eq:single_orbit_real_QGT}
\end{align}
where the sum runs over 
$1-\nu_\ell \le k<(l_\ell-\nu_\ell)/2$, 
and coefficients $x_{\ell,k}$, $y_{\ell,k},z_\ell$
are real. 
 For scrambling Clifford dynamics, $l_\ell\sim D$, so these orbit
harmonics provide $O(D)$ response channels, the same parametric number as the
spectral-gap channels entering the susceptibility of a single bulk GUE eigenstate.

\begin{figure}
    \centering
        \includegraphics[width=.9\linewidth]{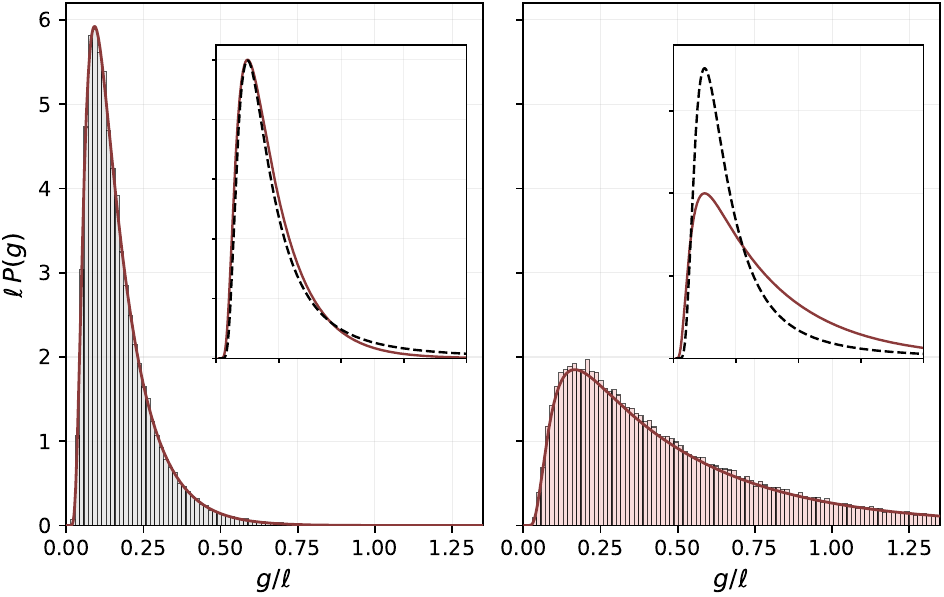} 
        \caption{
            QGT susceptibility distributions generated by random perturbations 
            supported on single primitive Clifford orbits,
            Eq.~\eqref{eq:P_g_orbits} (solid lines), 
            are compared with numerical sampling for primitive orbits extracted 
            from a brickwork Clifford circuit (histograms). 
            Left: unsigned periodic orbit. Right: signed 
            anti-periodic orbit.
            Insets compare the corresponding Clifford distributions 
            with the GUE fidelity-susceptibility distribution in the spectral bulk (dashed lines) 
            after a single normalization-preserving rescaling of the susceptibility scale. 
            The unsigned distribution nearly collapses onto the GUE result, 
            whereas the signed distribution remains visibly broader and lower at the peak. 
            At large susceptibility both Clifford distributions 
            fall below the algebraic GUE tail.
           }
           \label{fig2}
    \end{figure}

We sample isotropically from the transverse orbit subspace, taking the real
orbit-basis coefficients independently from $N(0,\sigma^2/l_\ell)$ (for an
orthonormal basis this fixes the mean perturbation strength to 
$\sigma^2$~\cite{footnote9}). 
The resulting weighted $\chi^2$ variable is characterized by
$\Phi_\ell(\chi)=\langle e^{-\chi g}\rangle$, with $g$ measured below in
units of $\sigma^2/2$. For long orbits its Laplace transform 
reduces to~\cite{footnote4,footnote8} 
\begin{align}
    \label{eq:Laplace_transformations}
\Phi_{\ell+}(\chi)
\simeq
\frac{\sqrt{l_\ell \chi}}{\sinh(\sqrt{l_\ell\chi})},
\quad 
\Phi_{\ell-}(\chi)
\simeq
\frac{1}{\cosh(\sqrt{l_\ell\chi})}.
\end{align}
Eqs.~\eqref{eq:Laplace_transformations} are 
entirely fixed by the 
primitive orbit length and sign factor, and
inverse Laplace transformation leads to 
the susceptibility distributions,  
\begin{align}
P_{\ell\pm}(g)
&=
\frac{\sqrt{l_\ell}}{\sqrt{\pi g^3}}
\sum_{n=0}^{\infty}
a_\pm(n,g)
e^{-(2n+1)^2\frac{l_\ell}{4g}},
\label{eq:P_g_orbits}
\end{align}
where 
$a_+(n,g)=
(2n+1)^2l_\ell/(2g)-1$, and 
$a_-(n,g)=(-1)^n(2n+1)$.
Because the Gaussian ensemble is isotropic within the orbit
subspace, these distributions are basis independent.  
Fig.~\ref{fig2} compares Eq.~\eqref{eq:P_g_orbits} with brickwork-circuit
numerics for signed and unsigned orbits of length $l_\ell=252$, showing
excellent agreement.

We next compare Eq.~\eqref{eq:P_g_orbits} with the standard single-eigenstate 
fidelity-susceptibility
distribution of the 
Gaussian Unitary Ensemble (GUE)~\cite{SierantZakrzewski2019,PennerOppenZarandZirnbauer2021}.
For $x=g/D$ and large $D$,
$P_{\rm GUE}(x)\propto x^{-5/2}
(3/4+1/x+1/x^2)e^{-1/x}$,
with the algebraic large-response tail
$P_{\rm GUE}(x)\sim x^{-5/2}$ originating from level repulsion in the 
random spectral gaps. 
 The shape is independent of the reference energy after local unfolding, 
with the local density of states 
affecting only the overall susceptibility scale. 
With deterministic orbit frequencies replacing random quasienergy gaps, 
the small-$g$ asymptotics of 
Eqs.~ \eqref{eq:P_g_orbits} 
nevertheless 
has a similar activated form,
 $P_{\ell\pm}(g)\propto g^{\nu_\ell-5/2}e^{-l_\ell/(4g)}$, 
 whereas the large-$g$ tails  are exponentially suppressed 
 $P_{\ell\pm}(g)\propto 
    e^{-\pi^2 g/(c_\nu l_\ell)}$,
 with sign-dependent constants $c_1=4$ and $c_0=1$ (as evident from Poisson summation of 
 Eq.~\eqref{eq:P_g_orbits}), in sharp contrast to the algebraic GUE tail.

Beyond the asymptotic tails, the bulk comparison reveals a striking 
distinction between signed and unsigned orbits.  
Under a single normalization-preserving rescaling of the susceptibility scale,
$P(x)\rightarrow P_a(x)=a^{-1}P(x/a)$, the unsigned-orbit distribution nearly
collapses onto the GUE result throughout its peak region, see inset in 
Fig.~\ref{fig2}. 
Since $x_{\rm pk}P(x_{\rm pk})$ is invariant under this rescaling,
matching the peak position leaves the peak height as a nontrivial prediction.
A single scale factor, $a\simeq0.39$, aligns
not only the peak position and height but also the overall width of the peak.
Quantitatively, the scale-invariant peak height $x_{\rm pk}P(x_{\rm pk})$
agrees to within $0.3\%$ between unsigned Clifford and GUE, while the relative
FWHM differs by only about $14\%$~\cite{footnote5}. 
No comparable collapse occurs for signed orbits. After aligning the peak
position, the distribution remains visibly broader than the GUE result, so
that its height and overall peak shape cannot be reproduced by the same
normalization-preserving rescaling.

The origin of this different behavior can be understood directly from the
response-channel hierarchy. For unsigned orbits, the soft modes form the
integer inverse-square tower $\lambda_k\propto k^{-2}$, closely paralleling
the ordered structure of an unfolded GUE spectrum,
$E_{n+k}-E_n\simeq k\Delta$, where $\Delta$ the mean level spacing. 
In the GUE, level repulsion suppresses
anomalously small gaps while spectral rigidity keeps the ordered levels
close to this mean ladder. The unsigned Clifford tower may therefore be
viewed as a perfectly rigid analogue of the typical GUE response
hierarchy. By contrast, the finite $\nu/2$-shift in the channel spectrum 
of signed orbits replaces
the integer tower by half-integers, concentrating more weight in the
softest modes and reducing the effective number of contributing channels,
which broadens the susceptibility distribution. In both cases 
the distinction between
Clifford and GUE becomes sharp for rare large responses, where residual
small-gap fluctuations in the GUE generate the algebraic tail absent in
the deterministic Clifford spectrum.

\begin{figure}
    \centering
    \vspace{-0.12cm}
        \includegraphics[width=.8\linewidth]{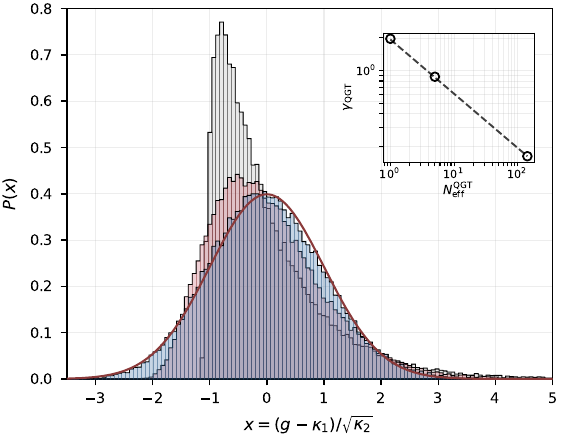} 
        \vspace{-.2cm}
        \caption{
            Many-orbit Gaussianization of QGT susceptibility distributions. 
            Histograms show finite-orbit channel simulations for the same 
            brickwork Clifford circuit as in Fig.~\ref{fig2}, including the longest 
            signed orbit (gray), the five longest signed orbits (red), and all nontrivial orbits (blue).
            The dark solid line shows a unit Gaussian distribution for comparison. 
            Inset: Orbit-cumulant skewness versus effective QGT channel number, 
            with the dashed line indicating the scaling 
            $\gamma^2_{\rm QGT}\propto 1/N_{\rm eff}^{\rm QGT}$, 
            expected when many channels contribute comparably to the variance.
             }
            \label{fig3}
\end{figure}

Extending now to random perturbations supported on multiple primitive orbits, 
the susceptibility is obtained by summing Eq.~\eqref{eq:single_orbit_real_QGT} 
over the participating orbits ${\ell}$, 
since the QGT is block diagonal in the primitive-orbit decomposition.  
When perturbation coefficients in different orbits are sampled independently, 
these contributions are independent and their cumulants add.
Consequently, when many comparable orbits participate and no single orbit dominates, 
the susceptibility fluctuations approach a Gaussian distribution, and
we characterize the approach to Gaussian statistics by the skewness
and effective number of QGT channels~\cite{footnote10}. 
For long orbits within a common sign sector,  
\begin{align}
\gamma_{\rm QGT}
\propto L_3/L_2^{3/2},
\qquad 
N_{\rm eff}^{\rm QGT}
\propto
L_2^2/L_4,
\label{eq:Neff_QGT}
\end{align}
respectively, where $L_\alpha= \sum_\ell l_\ell^\alpha$,
while
for mixtures of signed and unsigned orbits we use the 
cumulant definitions~\cite{footnote10}.

Thus, at fixed Hilbert-space dimension, different circuit architectures 
can approach Gaussian statistics differently through their distinct 
primitive-orbit structures. 
Fig.~\ref{fig3} extends the comparison of Fig.~\ref{fig2} 
to perturbations supported on multiple primitive orbits of the same brickwork circuit. 
As the number of participating orbits is increased, 
the distribution rapidly approaches a Gaussian form, 
as quantified in the inset by skewness and effective number of QGT channels.

This behavior sharply contrasts with random-matrix quantum geometry.
For a fixed unperturbed GUE Hamiltonian, a linear combination of independent
Gaussian perturbation matrices remains Gaussian,
changing the susceptibility distribution only through its overall scale.
Likewise, averaging over independent perturbation
directions self-averages their matrix-element numerators but leaves the 
same spectral gaps in the denominators.
Rare small gaps therefore continue to
generate the algebraic $g^{-5/2}$ tail, 
after ensemble averaging,
rather than producing an ordinary Gaussian central-limit regime.
Multi-orbit Gaussianization is thus a distinctive consequence of
the block structure of Clifford orbit geometry.

{\it Discussion:---}We have shown that
strongly scrambling Clifford circuits 
reproduce much of random-matrix quantum geometry, 
 despite being organized by a structure 
  very different from generic quantum chaos. 

  For Haar-random Clifford dynamics, 
we find that fixed nontrivial Pauli strings 
typically lie 
on primitive orbits whose lengths scale with the 
Hilbert-space dimension $D$, 
yielding the hierarchy of strongly responsive $\sim D^2$ 
channels and single-Pauli response $\sim D$, matching the 
leading scaling of random-matrix chaos. 
Random brickwork and global Clifford circuits 
are numerically consistent with the same leading orbit-length scaling beyond the Haar ensemble.
The resemblance also extends to susceptibility fluctuations. 
After a single scale adjustment, the bulk 
susceptibility distribution for random pertubations  
supported on an unsigned orbit closely tracks the GUE distribution. 
Differences become apparent for perturbations supported on signed orbits, 
and in rare and multi-orbit responses. Specifically, Clifford 
susceptibilities have exponential tails and Gaussianize 
across independently sampled Pauli orbits, 
whereas random-matrix response retains algebraic 
 tails generated by rare spectral gaps. 
The same Pauli-orbit structure, previously associated with anomalous Clifford
spectral statistics~\cite{Szombathy2025}, can thus  
provide a distinct route to
RMT-like quantum-geometry, 
without relying on random spectral gaps.

{\it Acknowledgments:---}The author acknowledges financial support from the
Brazilian funding agencies CNPq and FAPERJ.

{\it AI Use Disclosure:---}ChatGPT (OpenAI, GPT-5.6 Sol) was used to assist in
developing the proof strategy for the Pauli-orbit
theorem, implementing the numerical simulations, 
and preparing the manuscript. 
The author independently verified analytical and numerical 
results and takes full responsibility for this work.

\clearpage
\appendix

In this Appendix we describe the Clifford circuit architectures used in
the numerical simulations, present the numerical analysis
of Pauli-orbit lengths, and prove the typical orbit-length
scaling for Haar-random Clifford transformations.
We further detail the numerical construction and analytical
derivation of the quantum geometric susceptibility
distributions for single and multiple Pauli orbits.

\section{Appendix A: Circuit architectures}
\label{app:circuit_ensembles}

In the numerical simulations we consider three random Clifford ensembles
and one structured deterministic circuit:
(i) a Haar-random Clifford ensemble,
(ii) local random brickwork circuits,
(iii) global random circuits, and
(iv) a structured deterministic circuit. 
For all finite-length constructions we choose a circuit-length parameter
proportional to system size, $d=2N_q$. 
(For the local brickwork circuit, this extensive depth 
allows initially local perturbations to spread across the system, 
as required to access the strongly scrambling regime in a local circuit.) 
For the local brickwork and global
random circuits, $d$ counts circuit rounds. A local brickwork round consists
of an on-site $H/S$ layer followed by one nearest-neighbor CNOT layer, whereas
a global round contains the on-site layer followed by $2N_q$ sequentially
sampled all-to-all CNOT gates. For the structured circuit, $d$ counts the
individual homogeneous layers of the six-layer periodic sequence.
Thus $d$ should not be interpreted as an identical hardware circuit depth
across the three architectures.

{\it Haar-random Clifford ensemble:---}For the Haar-Clifford benchmark, 
we sample the induced Pauli-label
transformation uniformly from ${\rm Sp}(2N_q,2)$. A Clifford transformation
acts on binary Pauli labels through such a symplectic matrix. 
Overall phases and multiplication by Pauli operators affect at most the
sign of the transformed Pauli and therefore do not affect the label
orbit lengths considered here.

{\it Local random brickwork circuits:---}These circuits act on an open chain. 
In each round, $H$ and $S$ gates are
applied independently to every qubit with probability $p=0.6$. If both
gates are applied to the same qubit, $H$ is applied before $S$. This is
followed by a nearest-neighbor CNOT layer on alternating even and odd bonds.
On each active bond, the CNOT orientation is chosen independently with equal
probability.

{\it Global random circuits:---}In each round, $H$ and $S$
gates are applied independently to every qubit with probability $p=0.65$,
followed by $2N_q$ CNOT gates. For each CNOT, two distinct qubits are chosen
uniformly at random, with the control-target orientation chosen independently
with equal probability. Different CNOT gates within the same layer may
therefore share qubits.

{\it Structured deterministic circuit:---}This circuit uses the same 
open-chain geometry as the local brickwork
circuits, but with spatially homogeneous layers. Its gate sequence is
generated by periodically repeating the six-layer cycle
\begin{align}
U_{\rm cyc}
=
C^{\leftarrow}_{\rm odd}
C^{\leftarrow}_{\rm even}
S_{\rm all}
C^{\rightarrow}_{\rm odd}
C^{\rightarrow}_{\rm even}
H_{\rm all},
\end{align}
and taking the first $d=2N_q$ layers of the resulting sequence.
Here $H_{\rm all}$ and $S_{\rm all}$ denote Hadamard and phase gates applied
to every qubit. The CNOT layers act on the two nearest-neighbor bond
sublattices, with ``even'' and ``odd'' denoting the bonds
$(0,1),(2,3),\ldots$ and $(1,2),(3,4),\ldots$, respectively.
The arrows specify the CNOT orientation,
$C^{\rightarrow}$ applies ${\rm CNOT}_{q,q+1}$, whereas
$C^{\leftarrow}$ applies ${\rm CNOT}_{q+1,q}$ on the corresponding
bond sublattice.

\section{Appendix B: Pauli orbit lengths}

\subsection{Numerical orbit-length analysis}
\label{app:recurrence_numerics}

For the four circuit architectures defined above, we determine the orbit lengths
of local Pauli seeds using the binary symplectic representation.
Pauli operators modulo phase are represented by binary vectors
$v=(\mathbf{x},\mathbf{z})\in\mathbb F_2^{2N_q}$. 
The adjoint action of a Clifford circuit is then represented by a
binary symplectic matrix $M\in {\rm Sp}(2N_q,2)$,
\begin{align}
U^\dagger P_v U=\pm P_{Mv}.
\end{align}
For a local Pauli seed $P\in\{X_i,Y_i,Z_i\}$, we define its primitive label
orbit length by
\begin{align}
l_{\rm loc}(P_i^\mu)
=\min\{t>0: M^t v_i^\mu=v_i^\mu\}.
\label{app:eq:local_period}
\end{align}
Thus $U^{\dagger l_{\rm loc}}P_i^\mu U^{l_{\rm loc}}
=\pm P_i^\mu$, where the sign of the return distinguishes the periodic and
antiperiodic orbit sectors discussed in the main text.

The exponentially long periods are obtained algebraically, without
constructing the $2^{N_q}$-dimensional Hilbert-space unitary or iterating the
orbit for $O(l_{\rm loc})$ steps.  
For each seed $v$ we generate the sequence of vectors
\begin{align}
v,\,Mv,\,M^2v,\ldots .
\end{align}
Since these vectors
lie in the $2N_q$-dimensional vector space $\mathbb F_2^{2N_q}$,
they become linearly dependent after at most $2N_q+1$ terms.
Let $r\leq 2N_q$ denote the first step at which this occurs, and
\begin{align}
M^r v
+c_{r-1}M^{r-1}v
+\cdots
+c_1Mv
+c_0v
=0,
\end{align}
with $c_j\in\mathbb F_2$. 
The corresponding monic polynomial
\begin{align}
m_v(x)
=
x^r
+c_{r-1}x^{r-1}
+\cdots
+c_1x
+c_0
\end{align}
is the minimal polynomial of $M$ on the cyclic subspace generated by $v$ 
and, by construction, satisfies
\begin{align}
m_v(M)v=0.
\end{align}

The periodicity condition $M^t v=v$ is equivalently
\begin{align}
(M^t-I)v=0,
\end{align}
and the polynomial $p_t(x)\equiv x^t-1$ also annihilates $v$. 
Since $m_v(x)$ is the monic polynomial of smallest degree that annihilates $v$, 
polynomial division shows that it divides every polynomial that annihilates $v$, and hence 
$m_v(x)|p_t(x)$. 
The primitive orbit length is therefore
\begin{align}
l_{\rm loc}
=
\min\left\{
t>0:
m_v(x)| p_t(x)
\right\},
\end{align}
or equivalently
\begin{align}
l_{\rm loc}
=
\min\left\{
t>0: 
p_t(x)=0\,{\rm mod}\left(m_v(x)\right)
\right\}.
\label{app:eq:poly_order}
\end{align}

We then factor the minimal polynomial over $\mathbb F_2$ as
\begin{align}
m_v(x)
=
\prod_{a=1}^k f_a(x)^{e_a},
\end{align}
where the $f_a(x)$ are distinct irreducible polynomials of degree $d_a$.
For each factor we define its order
\begin{align}
t_a^{(e_a)}
=
\min\left\{
t>0:
f_a(x)^{e_a}| p_t(x)
\right\}.
\end{align}
Since $m_v(x)$ divides $p_t(x)$ if and only if every factor
$f_a(x)^{e_a}$ does, the full period is
\begin{align}
l_{\rm loc}
=
{\rm lcm}\left(
t_1^{(e_1)},\ldots,t_k^{(e_k)}
\right),
\end{align}
where ${\rm lcm}$ denotes the least common multiple.

It therefore remains to determine the order of each irreducible factor.
We first consider multiplicity one,
\begin{align}
t_a^{(1)}
=
\min\left\{
t>0:
x^t=1\pmod{f_a(x)}
\right\}.
\end{align}
If $f_a(x)$ is irreducible of degree $d_a$, the residue class of $x$
modulo $f_a(x)$ is a nonzero element of the finite field
$\mathbb F_{2^{d_a}}$.  Its multiplicative order therefore divides
the order of the multiplicative group
$\mathbb F_{2^{d_a}}^\times$, i.e. 
$t_a^{(1)}| 2^{d_a}-1$. 
Thus $t_a^{(1)}$ is the smallest divisor $t$ of $2^{d_a}-1$
for which
\begin{align}
x^t=1\,{\rm mod}\left(f_a(x)\right).
\end{align}
In practice it is determined efficiently by prime-factor reduction of
$2^{d_a}-1$.

For a repeated factor $f_a(x)^{e_a}$, characteristic two implies that
\begin{align}
x^{t_a^{(1)}2^s}-1
=
\left(
x^{t_a^{(1)}}-1
\right)^{2^s},
\end{align}
and the required multiplicity is reached for the smallest power
$2^s\geq e_a$, giving
\begin{align}
t_a^{(e_a)}
=
t_a^{(1)}
2^{\lceil\log_2 e_a\rceil},
\end{align}
where $\lceil x\rceil$ denotes the smallest integer greater than or
equal to $x$.

The polynomial degree is at most $2N_q=96$ for the largest systems
studied here, $N_q=48$.  As a direct check of the procedure, for small
systems we independently computed the orbit lengths by explicit
iteration of $v\mapsto Mv$ until the initial Pauli label returned.
The algebraic and direct orbit lengths agree exactly for every
local Pauli seed tested.

For the three random ensembles we sample jointly over independent
circuit realizations and uniformly chosen single-site Pauli seeds,
while for the deterministic structured circuit we include all $3N_q$
local seeds $\{X_i,Y_i,Z_i\}$.  For the random ensembles the number of
samples decreases with system size, from approximately $300$, $220$,
and $180$ samples at the smallest sizes for Haar Clifford, brickwork,
and global circuits, respectively, to $40$, $12$, and $8$ samples at
$N_q=48$.

For each $N_q$ we characterize the typical orbit length by
\begin{align}
\log_2 l_{\ell,\rm typ}(N_q)
=
{\rm median}\,\left(\log_2 l_{\rm loc}\right).
\end{align}
The symbols in Fig.~1 in the main text show $\log_2 l_{\ell, \rm typ}$, while
the error bars span the 25th-75th percentile interval of the same
distribution.  They therefore characterize the spread of the
orbit-length distribution rather than the statistical uncertainty of
the median.  
The random brickwork
and global-circuit numerics are consistent with the same leading
Hilbert-space scaling over the accessible system sizes, whereas the
deterministic structured circuit exhibits pronounced finite-size and
architecture-dependent orbit-length effects.

\subsection{Typical orbit length of Haar-random Clifford circuits}
\label{app:haar_recurrence}

The numerical construction above determines the orbit length of a given
Pauli seed from the minimal polynomial of the corresponding binary
symplectic transformation.  For uniformly random Clifford evolution one can
go further and determine the asymptotic scale of this orbit length
analytically. 
Large orders of random matrices over finite fields and characteristic-polynomial
statistics in finite classical groups have been studied 
extensively~\cite{Schmutz1995,Fulman1999}. Here we address a different quantity:
the period of a fixed nonzero vector under a uniformly random
symplectic transformation.

{\it Typical Pauli-orbit theorem:---}Let $U$ be a uniformly random 
$N_q$-qubit Clifford transformation and
$P\neq \openone$ any fixed nonidentity Pauli string. 
Denote by $l_\ell(P)$ its primitive
Pauli-label period,
$U^{\dagger l_\ell(P)} P U^{l_\ell(P)}
=
\pm P$. 
Then there is a constant $C>0$ such that, with probability
tending to one,
\begin{align}
N_q-C\frac{N_q}{\log N_q}
\leq
\log_2 l_\ell(P)
\leq
N_q+1 .
\label{app:eq:haar_recurrence_bounds}
\end{align}
Thus, with $D=2^{N_q}$,
\begin{align}
l_\ell(P)=D^{1-o(1)} .
\end{align}
The theorem concerns the Pauli label, and therefore allows the sign in the
first equation.  Exact return to $P$ occurs after either $l_\ell(P)$ or
$2l_\ell(P)$ steps and consequently has the same asymptotic exponent.

The upper bound in Eq.~\eqref{app:eq:haar_recurrence_bounds} follows
immediately from the maximal-element-order bound for binary symplectic
groups~\cite{Spiga2013}. Indeed, the Pauli-label period is at most
the order of the induced $M\in{\rm Sp}(2N_q,2)$, and hence
\begin{align}
l_\ell(P)
\leq
{\rm ord}(M)
\leq
2^{N_q+1}.
\end{align}
The remainder of the proof establishes the lower bound.

{\it Outline of proof:---}It is useful to first describe the proof 
 in terms of the invariant-block structure of the symplectic map $M$. 

The characteristic polynomial $\chi_M$
decomposes the binary Pauli-label space into invariant sectors associated
with its irreducible factors. 
Symplecticity organizes these factors into reciprocal atoms of different types,
 whose natural period scales are controlled by their degree. 
While repeated factors may carry nontrivial Jordan structure, 
we show that with probability approaching one all but $o(N_q)$ of the total
degree of all invariant blocks is carried by large multiplicity-one atoms. 

On these retained
sectors the dynamics is semisimple and may be diagonalized over a suitable
finite-field extension of $\mathbb F_2$. A sector of degree $2d$ has eigenvalues
associated with a root $\alpha$ of the corresponding irreducible factor,
and its period is the multiplicative order $r(\alpha)$, 
i.e. the smallest positive integer $r$ such that $\alpha^r=1$. 
Symplecticity constrains this order to divide $2^d-1$ or $2^d+1$, and we
show that for the retained sectors it is typically nearly maximal,  
$2^{d-o(d)}$, i.e. its exponential scale is set by the half-degree $d$.

A uniformly random nonzero Pauli label has a nonzero component in every
retained sector with probability approaching one. Its period must
therefore be a common multiple of all retained sector periods. 
We show that the least common multiple of the sector periods differs from
their product by only $o(N_q)$ on the logarithmic scale. 
Since the retained sectors carry total degree $2N_q-o(N_q)$, their
half-degrees satisfy $\sum_i d_i=N_q-o(N_q)$. The least common multiple
of their periods therefore has the leading scale
$2^{\sum_i d_i-o(N_q)}=2^{N_q-o(N_q)}$, giving
$\log_2 l_\ell(P)=N_q-o(N_q)$. 
Transitivity of the symplectic action then
extends the result from a random nonzero label to any fixed nonzero Pauli
seed.

For convenience, the polynomial counting is first carried out in the
uniform ensemble of reciprocal polynomials and subsequently transferred
to the characteristic-polynomial distribution of a uniformly random
symplectic matrix. 
We now make these statements quantitative.

{\it Reciprocal-polynomial decomposition:---}For clarity we set 
$N=N_q$ in the remainder of the proof.
Throughout the proof, $C,c>0$ denote constants independent of $N$
whose values may change from line to line. 
For $M\in{\rm Sp}(2N,2)$, the characteristic polynomial
$\chi_M(x)$ is monic, reciprocal, and of degree $2N$.
Indeed, if $J$ denotes the symplectic form, then
$M^{-1}=J^{-1}M^T J$, so that $M$ and $M^{-1}$ have the same
characteristic polynomial. Since $\det M=1$,
\begin{align}
\chi_{M^{-1}}(x)=x^{2N}\chi_M(x^{-1}),
\end{align}
and hence $\chi_M$ is reciprocal. 
It is useful first to consider the auxiliary ensemble
$\mathcal R_N$ of all monic reciprocal polynomials of degree $2N$
and constant term one,
\begin{align}
\mathcal R_N
=
&\bigg\{
x^{2N}
+a_1x^{2N-1}
+\cdots
+a_{N-1}x^{N+1}
+a_Nx^N
\nonumber\\
&\quad 
+a_{N-1}x^{N-1}
+\cdots
+a_1x
+1
:\;
a_j\in\mathbb F_2
\bigg\},
\end{align}
and note that 
$|\mathcal R_N|=2^N$.

For a polynomial $f(x)$ with nonzero constant term we define
\begin{align}
f^*(x)
= 
x^{\deg f}f(x^{-1}).
\end{align}
The irreducible factors of a reciprocal polynomial can be grouped into
\emph{reciprocal atoms} $A$ of three types 
\begin{align}
&A_0=(x+1)^2,
&&d(A_0)=1,
\nonumber\\
&A=f=f^*,
&&\deg f=2d(A),
\nonumber\\
&A=gg^*,
&&\deg g=\deg g^*=d(A),\quad g\neq g^* .
\end{align}
Here $f$ is irreducible and self-reciprocal, while
$g$ and $g^*$ are distinct irreducible reciprocal partners.
The factor $(x+1)$ necessarily occurs with even multiplicity in a
reciprocal polynomial of even degree over $\mathbb F_2$, which motivates
the definition of $A_0$.

Every $F\in\mathcal R_N$ therefore has a unique factorization
\begin{align}
F(x)
=
\prod_A A(x)^{m_A},
\qquad
\sum_A m_A d(A)=N .
\label{app:eq:half_degree_budget}
\end{align}
Notice that we here introduce the half-degree $d(A)={\rm deg}A/2$ 
for later convenience.
Below we will see that this is the natural variable controlling 
the exponential scale of the sector period.

The ensemble $\mathcal R_N$ has a particularly simple divisibility
property. If $B$ is any reciprocal polynomial of degree $2b$ with
$b\leq N$, then multiplication by $B$ gives a bijection between
$\mathcal R_{N-b}$ and the elements of $\mathcal R_N$ divisible by $B$,
since the quotient of two monic reciprocal polynomials with constant
term one is again reciprocal. Hence, for a uniformly chosen
$F\in\mathcal R_N$,
\begin{align}
{\rm Prob}(B| F)=2^{-b}.
\end{align}
In particular, for an atom of half-degree $d$,
\begin{align}
{\rm Prob}\left(A^j| F\right)
=
\begin{cases}
2^{-jd}, & jd\leq N,\\
0, & jd>N.
\end{cases}
\label{app:eq:atom_probability}
\end{align}
The number $a_d$ of reciprocal atoms of half-degree $d$ obeys the
elementary bound
\begin{align}
a_d
\leq
C\,\frac{2^d}{d}.
\label{app:eq:atom_count}
\end{align}
Indeed, reciprocal-pair atoms are bounded by the number of degree-$d$
irreducible polynomials, while a self-reciprocal irreducible of degree
$2d$ has roots obeying $\alpha^{2^d+1}=1$ and their number obeys the
same bound. 
The extra factor $1/d$, compared with the crude $2^d$
count of arbitrary reciprocal polynomials of degree $2d$, will be
important below in controlling the common-divisor loss.

We now set
\begin{align}
m=N^{1/4},
\end{align}
and retain only atoms with $d(A)>m$ and multiplicity $m_A=1$,
denoting their set by $\mathcal A_{\rm ret}$. 
Let
\begin{align}
D_{\rm disc}
=
N-\sum_{A\in\mathcal A_{\rm ret}}d(A)
\end{align}
denote the total discarded half-degree. It receives contributions from
small atoms with $d(A)\leq m$ and from large atoms occurring with
multiplicity at least two. Using
$m_A{\bf 1}_{m_A\geq2}
\leq2\sum_{j\geq2}{\bf 1}_{m_A\geq j}$,
Eqs.~\eqref{app:eq:atom_probability} and
\eqref{app:eq:atom_count} give
\begin{align}
\mathbb E D_{\rm disc}
&\leq
\sum_{d\leq m}a_d d\sum_{j\geq1}2^{-jd}
+
2\sum_{d>m}a_d d\sum_{j\geq2}2^{-jd}
=
O(m),
\end{align}
where the dominant contribution comes from the first term, while the second
is exponentially small in $m$.
Markov's inequality therefore gives
\begin{align}
{\rm Prob}(D_{\rm disc}>N/\log N)
=
O\left(N^{-3/4}\log N\right).
\end{align}
Consequently, since the probability that
$D_{\rm disc}>N/\log N$ vanishes as $N\to\infty$, with probability
approaching one we have
\begin{align}
\sum_{A\in\mathcal A_{\rm ret}}d(A)
=
N-D_{\rm disc}
\geq
N-\frac{N}{\log N}.
\label{app:eq:retained_half_degree}
\end{align}
Thus far, we have shown that almost all of the half-degree is carried by
large, multiplicity-one atoms. We next show that each such retained atom
has an order that is nearly maximal on the scale set by its half-degree.

{\it Orders of the retained atoms:---}Let $r(A)$ denote the multiplicative 
 order of a root of one irreducible
factor belonging to $A$. For an atom of half-degree $d$, this order divides
$2^d-1$ for a reciprocal-pair atom and $2^d+1$ for a self-reciprocal atom.
Indeed, in the first case the root lies in $\mathbb F_{2^d}^{\times}$ and
 $\alpha^{2^d-1}=1$,
while in the second self-reciprocity gives
$\alpha^{-1}=\alpha^{2^d}$ and hence $\alpha^{2^d+1}=1$.
Thus, in either case, the natural maximal scale of the sector period is
$2^d$. 
We next show that retained atoms with anomalously small order are rare,
so that their periods typically reach this scale up to subexponential
corrections.

To this end, we first note that the number of roots whose multiplicative
order is at most
\begin{align}
R_d=2^{d-C_0d/\log d}
\end{align}
can be bounded as
\begin{align}
\#\{\,\alpha:\ {\rm ord}(\alpha)\leq R_d\,\}
\lesssim
2^{d-cd/\log d},
\end{align}
for suitable constants $C_0>c_0>0$ and $c=C_0-c_0$.
Thus, roots whose order is subexponentially smaller than the natural
scale $2^d$ are exponentially rare on the scale of the available roots.

To see this, the number of elements of a cyclic group of order $Q$ with
order at most $R$ obeys
\begin{align}
\sum_{\substack{s| Q\\s\leq R}}\varphi(s)
\leq
R\,\tau(Q),
\label{app:eq:small_order_count}
\end{align}
where $\varphi$ is Euler's totient function and $\tau(Q)$ the divisor
function. A standard bound on the divisor function~
(see e.g. Ref.~\cite{HardyWright}, Chap.~XVIII, Theorem~317),
$\log\tau(n)\leq C\log n/\log\log n$, implies for sufficiently large $d$
\begin{align}
\tau(2^d\pm1)
\leq
2^{c_0d/\log d}.
\end{align}
Since the relevant roots lie in cyclic groups of order $2^d\pm1$, choosing
$C_0>c_0$ gives
\begin{align}
R_d\,\tau(2^d\pm1)
\lesssim
2^{d-cd/\log d},
\qquad c=C_0-c_0>0,
\end{align}
which proves the stated bound.

Every atom with $r(A)<R_d$ contains at least one such root, so the number
$b_d$ of anomalously small-order atoms of half-degree $d$ obeys
$b_d\lesssim 2^{d-cd/\log d}$.
A specified atom of half-degree $d$ occurs in a uniformly chosen
$F\in\mathcal R_N$ with probability $2^{-d}$, and 
\begin{align}
{\rm Prob}&\bigl(
\exists\, A|F:\ d(A)=d,\ r(A)<R_d
\bigr)
\nonumber\\
&\lesssim
b_d\,2^{-d}
\lesssim
2^{-cd/\log d}.
\end{align}

Summing over the retained range $d>m=N^{1/4}$,
\begin{align}
{\rm Prob}&\bigl(
\exists\,A\in\mathcal A_{\rm ret}:\ r(A)<R_{d(A)}
\bigr)
\nonumber\\
&\lesssim
\sum_{d>m}^{N}2^{-cd/\log d}
\lesssim
N\,2^{-c'm/\log m},
\end{align}
for some constant $c'>0$.
This probability vanishes faster than any inverse power of $\log N$.
Thus, with probability approaching one, every retained atom obeys 
\begin{align}
\log_2 r(A)
\geq
d(A)-C_0\frac{d(A)}{\log d(A)}.
\label{app:eq:atom_near_maximal_order}
\end{align}
Since $d(A)>m=N^{1/4}$ for all retained atoms,
\begin{align}
\sum_{A\in\mathcal A_{\rm ret}}
\frac{d(A)}{\log d(A)}
\leq
\frac{N}{\log m}
=
O\left(\frac{N}{\log N}\right),
\end{align}
and combining 
with Eq.~\eqref{app:eq:retained_half_degree} gives
\begin{align}
\sum_{A\in\mathcal A_{\rm ret}}\log_2 r(A)
\geq
N-O\left(\frac{N}{\log N}\right).
\label{app:eq:product_order}
\end{align}
Thus the product of the retained sector periods already has the desired
Hilbert-space exponential scale. 
The remaining issue is to control the loss
when this product is replaced by their least common multiple.

{\it Least-common-multiple of the sector periods:---}The full period
is controlled by the least common multiple of the
individual sector periods, rather than their product. For arbitrary
positive integers $r_1,\ldots,r_K$ one has
\begin{align}
{\rm lcm}(r_1,\ldots,r_K)
\geq
\frac{\prod_i r_i}
{\prod_{i<j}{\rm gcd}(r_i,r_j)}.
\label{app:eq:product_lcm_bound}
\end{align}
This inequality follows directly by comparing the prime valuations on
both sides.

For two reciprocal atoms of half-degrees $d_i$ and $d_j$, each order
divides $2^{2d_i}-1=(2^{d_i}+1)(2^{d_i}-1)$, and likewise for $d_j$. Hence
\begin{align}
\log_2{\rm gcd}\!\left(r(A_i),r(A_j)\right)
<
2\,{\rm gcd}(d_i,d_j),
\label{app:eq:order_gcd_bound}
\end{align}
where we used
\begin{align}
{\rm gcd}(2^a-1,2^b-1)
=
2^{{\rm gcd}(a,b)}-1.
\end{align}

For a uniformly random reciprocal polynomial $F$, consider two distinct
reciprocal atoms $A$ and $B$ appearing in its factorization. To bound the
contribution from retained atoms, it is sufficient to sum over all such
distinct atom pairs in $F$, since the retained pairs form only a subset
of these. 
For distinct atoms $A$ and $B$ with
$d(A)+d(B)\leq N$, we have again
\begin{align}
{\rm Prob}(AB| F)=2^{-d(A)-d(B)},
\end{align}
which, together with Eq.~\eqref{app:eq:atom_count}, gives
\begin{align}
\mathbb E
\sum_{\substack{A\neq B\\ A| F,\,B| F}}
{\rm gcd}\!\left(d(A),d(B)\right)
&\leq
C\sum_{d,e\leq N}
\frac{{\rm gcd}(d,e)}{de},
\label{app:eq:gcd_sum}
\end{align}
where the natural constraint $d+e\leq N$ has been relaxed to
$d,e\leq N$ to obtain an upper bound. 
Using then
${\rm gcd}(d,e)=\sum_{k| d,\,k| e}\varphi(k)$,
we write $d=kj$ and $e=k\ell$ and obtain
\begin{align}
\sum_{d,e\leq N}\frac{{\rm gcd}(d,e)}{de}
&\leq
C(\log N)^2
\sum_{k\leq N}\frac{\varphi(k)}{k^2}
=
O\bigl((\log N)^3\bigr),
\end{align}
where we used $\varphi(k)\leq k$ and
$\sum_{k\leq N}k^{-1}=O(\log N)$.
With this we can estimate 
the logarithmic loss from common divisors in
Eq.~\eqref{app:eq:product_lcm_bound}
\begin{align}
{\cal L}_{\rm gcd}
=
\frac12
\sum_{\substack{A,B\in\mathcal A_{\rm ret}\\A\neq B}}
\log_2{\rm gcd}\!\left(r(A),r(B)\right)
\end{align}
to be on average 
\begin{align}
\mathbb E\,{\cal L}_{\rm gcd}
=
O\bigl((\log N)^3\bigr),
\end{align}
and Markov's inequality with threshold $N/\log N$ tells 
us
\begin{align}
{\rm Prob}\left(
{\cal L}_{\rm gcd}>\frac{N}{\log N}
\right)
=
O\left(\frac{(\log N)^4}{N}\right).
\end{align}
Thus, with probability approaching one, the common-divisor loss gives only
a subleading correction to the logarithm of the product, and the estimate of
Eq.~\eqref{app:eq:product_order} also holds for the least common multiple,
i.e.
\begin{align}
\log_2
{\rm lcm}_{A\in\mathcal A_{\rm ret}}r(A)
\geq
N-C\frac{N}{\log N}.
\label{app:eq:large_reciprocal_lcm}
\end{align}
More quantitatively, denoting by $q_N$ the relative size of the set of
reciprocal polynomials for which
Eq.~\eqref{app:eq:large_reciprocal_lcm} fails, the preceding estimates
and a union bound give
\begin{align}
q_N=o\left((\log N)^{-3}\right).
\label{app:eq:bad_reciprocal_set}
\end{align}
It 
remains to transfer this counting result from the auxiliary
uniform reciprocal-polynomial ensemble to the characteristic polynomial
of a uniformly random symplectic matrix.

{\it Transfer to a random symplectic matrix and a fixed Pauli seed:---}To this end we 
note that 
for $M$ uniform 
in ${\rm Sp}(2N,2)$ and every $F\in\mathcal R_N$, 
Fulman and Guralnick (see Theorem~2.5(2) in Ref.~\cite{FulmanGuralnick2026}),
give a pointwise bound
\begin{align}
{\rm Prob}(\chi_M=F)
\leq
C(\log N)^3\,2^{-N}.
\end{align}
This allows us 
to bound the probability that the characteristic polynomial 
of a random symplectic matrix lies in the bad set $\mathcal B_N$ 
of reciprocal polynomials for
 which Eq.~\eqref{app:eq:large_reciprocal_lcm} fails, 
 by
\begin{align}
{\rm Prob}(\chi_M\in\mathcal B_N)
&\leq
|\mathcal B_N|\,C(\log N)^3\,2^{-N}
\nonumber\\
&=
C(\log N)^3q_N
\longrightarrow0,
\end{align}
where we used that 
 $|\mathcal B_N|=2^Nq_N$,
and the last step follows from
Eq.~\eqref{app:eq:bad_reciprocal_set}.
Consequently, 
for a uniformly random
$M\in{\rm Sp}(2N,2)$
\begin{align}
\log_2
{\rm lcm}_{A\in\mathcal A_{\rm ret}(\chi_M)}r(A)
\geq
N-C\frac{N}{\log N}
\end{align}
 with probability approaching one.
The final step is to turn our statement about the orders $r(A)$
of factors of the characteristic polynomial $\chi_M$
into a statement about actual periods of vectors under $M$,
which we denote by
\begin{align}
l_M(v)=\min\{t\geq1:M^t v=v\}.
\end{align}

To this end, each retained atom $A$ of $\chi_M$ defines an invariant
subspace
\begin{align}
W_A=\ker A(M).
\end{align}
Since $A$ occurs with multiplicity one and is coprime to the remaining
factors of $\chi_M$, the primary decomposition gives
\begin{align}
\dim W_A=\deg A=2d(A).
\end{align}
Moreover, every nonzero vector in $W_A$ has period $r(A)$.
Indeed, for a self-reciprocal irreducible atom, $W_A$ can be identified
with $\mathbb F_{2^{2d(A)}}$, with $M$ acting as multiplication by a root
$\alpha$ of $A$, so that $M^t v=v$ precisely when $\alpha^t=1$.
For a reciprocal-pair atom $A=gg^*$,
$W_A=W_g\oplus W_{g^*}$, and the two corresponding roots
$\alpha$ and $\alpha^{-1}$ have the same multiplicative order $r(A)$,
so the same conclusion holds.

We now show that a random nonzero vector has a nonzero component in every
retained sector with probability approaching one. Choose $v$, independently
of $M$, uniformly among the nonzero vectors of $\mathbb F_2^{2N}$.
Conditional on $M$, writing $v_A$ for the projection of $v$ onto $W_A$,
\begin{align}
{\rm Prob}(v_A=0| M)
=
\frac{2^{2N-2d(A)}-1}{2^{2N}-1}
<
2^{-2d(A)}.
\end{align}
Since $d(A)>m=N^{1/4}$ and there are at most $N$ retained atoms, 
\begin{align}
{\rm Prob}\bigl(
v_A=0\ \text{for some }A\in\mathcal A_{\rm ret}(\chi_M)
| M
\bigr)
\leq
N\,2^{-2N^{1/4}}.
\end{align}
Thus, with probability approaching one, $v$ has a nonzero component in
every retained sector. Its period must then be divisible by every
$r(A)$, and hence
\begin{align}
l_M(v)
\geq
{\rm lcm}_{A\in\mathcal A_{\rm ret}(\chi_M)}r(A).
\end{align}
Combining this with the preceding high-probability bound on the least common
multiple gives
\begin{align}
{\rm Prob}_{M,v}\left(
\log_2 l_M(v)
\geq
N-C\frac{N}{\log N}
\right)
\longrightarrow1.
\end{align}

It remains to remove the randomness of the seed. The group
${\rm Sp}(2N,2)$ acts transitively on nonzero vectors. Thus, for any two
nonzero vectors $v$ and $w$, there exists $S\in{\rm Sp}(2N,2)$ such that
$w=Sv$. Since
$l_M(w)=l_{S^{-1}MS}(v)$
and the uniform measure on ${\rm Sp}(2N,2)$ is invariant under
conjugation, the distribution of $l_M(v)$ is the same for every fixed
$v\neq0$. 
Therefore the lower bound applies to the binary label of
any fixed nontrivial Pauli operator.

A uniformly sampled projective Clifford transformation induces a
uniform element of ${\rm Sp}(2N,2)$, since the Clifford-to-symplectic
homomorphism is surjective and all fibers have equal size. This proves
the lower bound in Eq.~\eqref{app:eq:haar_recurrence_bounds} 
 and, together with the upper bound established above, completes the proof.
The depth-$O(N)$ brickwork and global random circuits considered 
in the main text are numerically consistent with the same
leading orbit-length exponent, but this observation is not implied by the
theorem above.

\section{Appendix C: QGT distributions}

\subsection{Numerical construction of single and many-orbit distributions}
\label{app:numerical_single_orbit}

{\it Orbit-resolved distributions:---}For the single-orbit 
distributions shown in Fig.~2 of the main text,
we use a representative realization of the local random brickwork circuit
defined in Sec.~\ref{app:circuit_ensembles}, with $N_q=8$ qubits,
depth $d=16$,  
and a fixed random seed.  We construct the primitive signed
Pauli orbits of the adjoint action and select one long unsigned and one long
signed orbit, both with length $l_\ell=252$. 
For these two orbits we sample Gaussian perturbations supported entirely
within the respective orbit. 
Specifically, we form a real hermitian orbit basis. 
For paired modes this gives two
real Gaussian amplitudes $x_{\ell,k}$ and $y_{\ell,k}$, while a
self-conjugate mode contributes a single real amplitude $z_\ell$ when
$l_\ell+\nu_\ell$ is even. Here $\nu_\ell=0$ for an unsigned orbit 
and $\nu_\ell=1$ for a signed orbit. 
For a random perturbation supported on the
selected orbit, with independent Gaussian coefficients of variance
$\sigma^2/l_\ell$, the diagonal QGT element is then calculated from
\begin{align}
g[V_\ell]
&=
\sum
\frac{x_{\ell,k}^2+y_{\ell,k}^2}
{4\sin^2\left[\pi(k+\nu_\ell/2)/l_\ell\right]}
+
\frac{z_\ell^2}{4}
\delta_{l_\ell+\nu_\ell,{\rm even}},
\end{align}
where the sum is over $1-\nu_\ell\le k<(l_\ell-\nu_\ell)/2$. For $\nu_\ell=0$
the zero mode is omitted, while signed orbits have a half-integer
shift and no zero-frequency channel.

In the numerical plots we measure $g$ in units of $\sigma^2/2$. The
histograms are obtained by Monte Carlo sampling of this finite weighted
$\chi^2$ expression for the primitive orbit extracted from the
Clifford circuit. 
Within a fixed sign sector, the single-orbit distribution depends only 
on the orbit length and the boundary index, and 
we verified that the comparison is insensitive to the particular primitive
orbit selected. 
The resulting histograms are excellently described 
by the inverse Laplace transforms of the 
 scaling forms $\Phi_+(x)=
\sqrt{x}/\sinh\sqrt{x}$, and 
$\Phi_-(x)
=
1/\cosh\sqrt{x}$,
with $x=l_\ell\chi$, as discussed in the main text.  
Finite-length deviations from the scaling-limit
cumulants decrease rapidly with $l_\ell$. For the $l_\ell=252$ orbits used
in the main text figure, they are already below the resolution 
of the plotted distributions.

{\it Many-orbit distributions:---}The many-orbit Gaussianization, 
shown in Fig.~3 of the main text, is obtained 
from the same representative brickwork Clifford realization used in 
Fig.~2. Instead of restricting the perturbation to a 
single primitive orbit, we successively include the longest signed orbit, 
the five longest signed orbits, and finally all 394
primitive orbits of length $l_\ell>1$. 
These comprise 132 signed and 262 unsigned orbits.
The remaining two length-one orbits, corresponding to
the identity and a nontrivial conserved Pauli string,
are unsigned and do not contribute to the susceptibility.

For each set of active orbits we use the 
primitive sign-aware channel spectrum
$\lambda_{\ell,k}
=
1/(4\sin^2\left[
\pi(k+\nu_\ell/2)/l_\ell
\right])$,
with the unsigned zero mode omitted and signed orbits treated by the half-integer 
shift, and sample for each active set 
independent Gaussian perturbation amplitudes in the real orbit-mode 
basis to compute the weighted-$\chi^2$ sum for $g$. 
Resulting distributions are centered and normalized by their exact finite-channel cumulants,
$x=(g-\kappa_1)/\sqrt{\kappa_2}$,
and compared with the unit Gaussian. The inset shows the corresponding skewness 
$\gamma_{\rm QGT}=\kappa_3/\kappa_2^{3/2}$ 
as a function of the effective number 
of QGT channels $N_{\rm eff}^{\rm QGT}=(\sum_\ell\kappa_{2,\ell})^2/
\sum_\ell\kappa_{2,\ell}^2$, where $\kappa_{2,\ell}$ the finite-channel variance 
contribution of orbit $\ell$. In the long-orbit limit, $\kappa_{2,\ell}\simeq c^{\nu_\ell}_2 l_\ell^2$, 
with $c_2^+=1/90$ and $c_2^-=1/6$.

As a numerical consistency check, for small systems we also evaluated the
QGT directly from the Floquet eigenstates and verified that it agrees with
the orbit-channel expression to machine precision, including for
antiperiodic primitive orbits.

\subsection{Mode products}

We now derive the single-orbit mode product, including both periodic and antiperiodic 
primitive Pauli orbits. Let the signed orbit length be $(l_\ell,\nu_\ell)$, 
with $\nu_\ell=0$ for an unsigned orbit and $\nu_\ell=1$ for a signed orbit. 
The channel momenta are shifted according to
\begin{align}
\theta_{\ell,k}
&=
\pi(k+\nu_\ell/2)/l_\ell.
\end{align}
For $\nu_\ell=0$, the zero mode is omitted. 
For $\nu_\ell=1$, the half-integer shift removes the zero-frequency channel. 
In the real Hermitian channel basis the Laplace transform 
of the single-orbit QGT contribution is
\begin{align}
\Phi_{\ell,\nu_\ell}(\chi)
&=
\prod
\frac{\sin^2\theta_{\ell,k}}
{\sin^2\theta_{\ell,k}+\chi/l_\ell}
\left(1+\frac{\chi}{l_\ell}\right)^{-\frac12
\delta_{l_\ell+\nu_\ell,{\rm even}}},
\end{align}
with product over values 
${1-\nu_\ell\leq k<(l_\ell-\nu_\ell)/2}$. 
The final factor accounts for the possible self-conjugate mode at
$\theta_{\ell,k}=\pi/2$.
We here recall that we sample the coefficients isotropically in the transverse orbit subspace 
with variance $\sigma^2/l_\ell$, so that the rms perturbation strength remains finite 
for $l_\ell\to\infty$, and measure $g$ in units of $\sigma^2/2$.

For the unsigned case, $\nu_\ell=0$, we use that
\begin{align}
\prod_{k=1}^{l_\ell-1}\sin^2\left(\pi k/l_\ell\right)
&=
2^{2(1-l_\ell)} l_\ell^2,
\end{align}
\begin{align}
\prod_{k=1}^{l_\ell-1}
\left(
\sin^2\left(\pi k/l_\ell\right)+\chi/l_\ell
\right)
&=
(l_\ell/\chi)2^{2(1-l_\ell)} 
\sinh^2\left(l_\ell\mu\right),
\end{align}
with $\mu=\frac12\operatorname{arcosh}(1+2\chi/l_\ell)$,
implying that
\begin{align}
\prod_{k=1}^{l_\ell-1}
\frac{\sin^2\left(\pi k/l_\ell\right)}{\sin^2\left(\pi k/l_\ell\right)+\chi/l_\ell}
&=
\frac{\chi l_\ell} 
{\sinh^2\left(l_\ell\mu\right)}.
\end{align}
Using symmetry of $\sin x$, the half-product thus gives
\begin{align}
\prod_{1\leq k<l_\ell/2}
\frac{\sin^2\left(\pi k/l_\ell\right)}{\sin^2\left(\pi k/l_\ell\right)+\chi/l_\ell}
&=
\begin{cases}
\sqrt{1+\chi/l_\ell}\frac{\sqrt{\chi  l_\ell}} 
{\sinh\left(l_\ell\mu\right)},
\quad l_\ell\, {\rm even},
\\
\frac{\sqrt{\chi l_\ell} } 
{\sinh\left(l_\ell\mu\right)},
\quad l_\ell\,\, {\rm odd},
\end{cases}
\end{align}
and the factor $\sqrt{1+\chi/l_\ell}$ cancels out,
resulting in 
\begin{align}
\Phi_{\ell+}(\chi)
&=
\frac{ \sqrt{l_\ell \chi}} 
{\sinh\left(l_\ell\mu\right)}.
\end{align}

For the signed case, $\nu_\ell=1$, 
$k$-values are shifted by one-half, and we notice that
\begin{align}
\prod_{k=0}^{l_\ell-1}\sin^2\left(\pi (k+1/2)/l_\ell\right)
&=
2^{2(1-l_\ell)},
\\
\prod_{k=0}^{l_\ell-1}
\left(
\sin^2\left(\pi (k+1/2)/l_\ell\right)+\chi/l_\ell
\right)
&=
2^{2(1-l_\ell)} 
\cosh^2\left(l_\ell\mu\right),
\end{align}
and thus
\begin{align}
\prod_{k=0}^{l_\ell-1}
\frac{\sin^2\left(\pi (k+1/2)/l_\ell\right)}{\sin^2\left(\pi (k+1/2)/l_\ell\right)+\chi/l_\ell}
&=
\frac{1} 
{\cosh^2\left(l_\ell\mu\right)}.
\end{align}
Reducing to the half-product as in case of the unsigned orbits, 
we then arrive at
\begin{align}
\Phi_{\ell-}(\chi)
&=
\frac{1} 
{\cosh\left(l_\ell\mu\right)}.
\end{align}
In the scaling limit $l_\ell\to\infty$, $\chi\to0$, with $x=l_\ell\chi$ 
fixed, one has $\mu\simeq\sqrt{\chi/l_\ell}$, and  
the two single-orbit scaling forms reduce to
\begin{align}
\Phi_+(\chi)
&\simeq
\frac{\sqrt{l_\ell\chi}}{\sinh\left(\sqrt{l_\ell\chi}\right)},
\qquad
\Phi_-(\chi)
\simeq
\frac{1}{\cosh\left(\sqrt{l_\ell\chi}\right)} .
\end{align}

\subsection{Gaussianization}

For perturbations supported on several primitive orbits, the Laplace transform factorizes as
\begin{align}
\Phi_+(\chi)
&\simeq
\prod_{\ell,+}
\frac{ \sqrt{l_\ell\chi}}{
\sinh\left(\sqrt{l_\ell\chi}\right)}
\simeq
e^{-\kappa^+_1 \chi + \frac{\kappa^+_2}{2}\chi^2
-\frac{\kappa^+_3}{6}\chi^3+...},
\end{align}
and 
\begin{align}
\Phi_-(\chi)
&\simeq
\prod_{\ell,-}
\frac{1}{
    \cosh\left(\sqrt{l_\ell\chi}\right)}
\simeq
e^{-\kappa^-_1 \chi + \frac{\kappa^-_2}{2}\chi^2
-\frac{\kappa^-_3}{6}\chi^3+...},
\end{align}
where $\kappa^\pm_j=c_j^\pm\sum_{\ell,\pm}l_\ell^j$
with $c^+_1=1/6$, $c^+_2=1/90$, $c^+_3=2/945$,
and $c^-_1=1/2$, $c^-_2=1/6$, $c^-_3=2/15$. 
For mixtures of signed and unsigned orbits 
the total cumulants are additive,
$\kappa_j=\kappa_j^+ + \kappa_j^-$.

\subsection{Inverse Laplace transform}

To invert the long-orbit scaling forms, 
\begin{align}
\Phi_{\ell+}(\chi)
=
\frac{\sqrt{l_\ell \chi}}{\sinh(\sqrt{l_\ell\chi})},
\quad
\Phi_{\ell-}(\chi)
=
\frac{1}{\cosh(\sqrt{l_\ell\chi})},
\end{align}
we employ the expansions
\begin{align}
\frac{x}{\sinh x}
&=
2x \sum_{n=0}^\infty e^{-(2n+1)x},
\\
\frac{1}{\cosh x}
&=
2\sum_{n=0}^\infty (-1)^n e^{-(2n+1)x},
\end{align}
to arrive at
\begin{align}
\Phi_{\ell+}(\chi)
&=
2 \sqrt{l_\ell \chi}
\sum_{n=0}^\infty
e^{-(2n+1)\sqrt{l_\ell \chi}}
\\
\Phi_{\ell-}(\chi)
&=
2\sum_{n=0}^\infty
(-1)^n e^{-(2n+1) \sqrt{l_\ell\chi}}.
\end{align}
Using then the inverse Laplace transformation
\begin{align}
\mathcal{L}^{-1}_{\chi\to g}
\left(
    e^{-a\sqrt{\chi}}
\right)
=
\frac{a}{2\sqrt{\pi g^3}}
e^{-\frac{a^2}{4g}},
\end{align}
we obtain the distribution stated in the main text,
\begin{align}
P_+(g)
&=
\frac{\sqrt{l_\ell}}{\sqrt{\pi}g^{3/2}}
\sum_{n=0}^{\infty}
\left[
\frac{(2n+1)^2l_\ell}{2g}-1
\right]
e^{-(2n+1)^2l_\ell/(4g)},
\\
P_-(g)
&=
\frac{\sqrt{l_\ell}}{\sqrt{\pi}g^{3/2}}
\sum_{n=0}^{\infty}
(-1)^n(2n+1)
e^{-(2n+1)^2l_\ell/(4g)},
\end{align}
and upon Poisson summation 
the alternative representations
\begin{align}
P_+(g)
&=
\frac{2\pi^2}{l_\ell}
\sum_{n=1}^{\infty}
(-1)^{n+1}n^2
e^{-\pi^2 n^2 g/l_\ell},
\\
P_-(g)
&=
\frac{\pi}{l_\ell}
\sum_{n=0}^{\infty}
(-1)^n(2n+1)
e^{-\pi^2(2n+1)^2g/(4l_\ell)}.
\end{align}


\begin{thebibliography}{34}
\bibitem{footnote2}
Notice that negatively signed orbits have anti-periodic
boundary conditions and no adjoint zero mode.
\bibitem{footnote3}
Specifically, the real basis reads
$X_{\ell,k}=(P_{\ell,k}
+P_{\ell,l_\ell-\nu_\ell-k})/\sqrt{2}$,
$Y_{\ell,k}=-i(P_{\ell,k}
-P_{\ell,l_\ell-\nu_\ell-k})/\sqrt{2}$,
for $1-\nu_\ell\le k<(l_\ell-\nu_\ell)/2$,
and self-conjugate mode
$P_{\ell,(l_\ell-\nu_\ell)/2}$
when $l_\ell+\nu_\ell$ is even.
\bibitem{footnote9}
For unsigned orbits, exact normalization would require
the variance $\sigma^2/(l_\ell-1)$, since the zero mode
is excluded. Since we focus on long orbits
$l_\ell\gg1$, we use $\sigma^2/l_\ell$
for both sectors throughout.
\bibitem{footnote4}
See Appendices for details of the circuit
architectures, the proof of the Pauli-orbit theorem,
and the derivation of the susceptibility distributions.
Codes used to generate numerical results
are available on Zenodo~\cite{Zenodo}.
\bibitem{footnote8}
Formally, we use the long-orbit scaling limit
$l_\ell\to\infty$, $\chi\to0$,
with $l_\ell\chi={\rm const}$.
\bibitem{footnote5}
For unsigned Clifford and GUE, respectively, we find
$x_{\rm pk}P(x_{\rm pk})=0.543$ and $0.542$,
and ${\rm FWHM}/x_{\rm pk}=1.542$ and $1.357$.
\end{thebibliography}
\end{document}